\documentclass[sigconf,nonacm]{acmart}

\usepackage{url}
\usepackage{hyperref}
\usepackage{lipsum} 
\usepackage{graphicx}
\usepackage{caption}
\usepackage{subcaption}
\usepackage{enumerate}
\usepackage{multirow}
\usepackage[most]{tcolorbox}
\usepackage{comment}
\usepackage{xspace}
\usepackage{booktabs}
\usepackage{tabularx}
\usepackage{array}
\usepackage{algorithm}
\usepackage{algpseudocode}

\newcommand{\cooltitle}{ArgueSpark}

\AtBeginDocument{%
  }

\setcopyright{acmlicensed}
\copyrightyear{2027}
\acmYear{2027}
\acmDOI{XXXXXXX.XXXXXXX}
\acmConference[CHI'27]{CHI Conference on Human Factors in Computing Systems}{June 03--05,
  2027}{Woodstock, NY}
\acmISBN{978-1-4503-XXXX-X/2018/06}

\begin{document}

\title[Designing an LLM-driven Argumentation Agent to Foster Critical Thinking]{Arguing with a Peer or an AI? Designing an LLM-driven Argumentation Agent to Foster Critical Thinking}
\thanks{Corresponding author: chenyang.wang@epfl.ch. This is the authors’ preprint version.}

\author{Chenyang Wang}
\orcid{0000-0002-9449-6953}
\affiliation{%
  \institution{EPFL}
  \streetaddress{Station 20}
  \city{Lausanne}
  \country{Switzerland}
  \postcode{1015}
}
\email{chenyang.wang@epfl.ch}

\author{Filippo Forte}
\orcid{0009-0002-5717-8240}
\affiliation{%
  \institution{EPFL}
  \streetaddress{Station 20}
  \city{Lausanne}
  \country{Switzerland}
  \postcode{1015}
}
\email{fortefilippo@outlook.com}

\author{Léane Wettstein}
\orcid{0009-0003-5068-7007}
\affiliation{%
  \institution{Bern University of Applied Sciences}
  \city{Bern}
  \country{Switzerland}
}
\email{leane.wettstein@bfh.ch}

\author{Steven P. Dow}
\orcid{0000-0002-1354-9866}
\affiliation{%
  \institution{University of California, San Diego}
  \city{La Jolla, California}
  \country{USA}
}
\email{spdow@ucsd.edu}

\author{Pierre Dillenbourg}
\orcid{0000-0001-9455-5119}
\affiliation{%
  \institution{EPFL}
  \streetaddress{Station 20}
  \city{Lausanne}
  \country{Switzerland}
  \postcode{1015}
}
\email{pierre.dillenbourg@epfl.ch}

\author{Thiemo Wambsganss}
\orcid{0000-0002-7440-9357}
\affiliation{%
  \institution{Bern University of Applied Sciences}
  \city{Bern}
  \country{Switzerland}
}
\email{thiemo.wambsganss@bfh.ch}

\renewcommand{\shortauthors}{Wang et al.}

%!TEX root = ../root.tex

\begin{abstract}

Enabling students to argue a position can foster higher-order thinking skills such as critical thinking. However, educators often struggle to scale argumentation exercises, especially in large classes, due to limited class time, difficulties in matching suitable peers, and students’ reluctance to genuinely disagree. We present ArgueSpark, an LLM-powered agent designed to support peer-argumentation exercises. ArgueSpark engages students in structured argumentative dialogue by presenting opposing viewpoints, prompting counterarguments, and promoting reflection. Following a three-stage iterative user-centred design process, we conducted a controlled study comparing ArgueSpark groups with peer-only groups (N=41). We analysed critical-thinking acts and argumentative moves in participants' dialogues, changes in their written arguments, and subjective feedback. Compared to peer-only groups, ArgueSpark prompted more evaluative critical-thinking acts and more challenging, disagreeing, and asserting moves. It also supported greater uptake of opposing perspectives in written arguments. We discuss implications for LLM-powered argumentation agents to support critical-thinking practices to complement peer exercises.
\end{abstract}




\maketitle

%!TEX root = ../root.tex
\section{INTRODUCTION}
\label{sec:intro}
In an era where information is increasingly ubiquitous and accessible, it has become essential for learning technologies to foster metacognitive skills rather than the rote memorisation of facts~\cite{stanton2021fostering}. 
The Organisation for Economic Cooperation and Development (OECD)’s Learning Compass 2030 underscores the importance of metacognitive skills and higher-order thinking skills, especially critical thinking, as core educational outcomes~\cite{oecd2025futureofeducation}. 
One strategy for fostering this higher-order skill is through the didactic process of argumentation~\cite{asterhan2016argumentation}, where students critically analyse information and formulate persuasive arguments.
Further, the process of considering counterarguments, taking alternative perspectives, and navigating consensus has been shown to promote critical thinking competencies~\cite{kuhn2015argumentation,duschl2002supporting}.
This approach can also enhance knowledge and understanding of students by challenging and letting them deeply engage with the course material~\cite{asterhan2016argumentation, jonassen2010arguing}.

Despite these benefits, implementing productive peer argumentation in classrooms remains difficult to scale.
Forming groups with disagreement requires teachers' additional attention and adds logistical overhead~\cite{liang2021learning}, which are key to articulating cognitive conflict for effective argumentative exchange and stimulating critical thinking~\cite{kang2004reexamining,kuhn2015argumentation}. 
Teachers have also identified curricular time as a barrier to classroom argumentation~\cite{sampson2012science}.
Moreover, interpersonal concerns can often discourage dissent and suppress the disagreement that makes argumentation productive: students may avoid or soften confrontation, preferring to ``play nice'', particularly with colleagues or in-group peers~\cite{zhou2025disagreeing}.
Therefore, these constraints motivate alternative ways to provide dialogical argumentation exercises when suitable peer interaction is difficult to arrange.

Recent advances in AI, LLMs, and NLP have enabled new forms of interactive personalised learning with Pedagogical Conversational Agents (PCAs).  
As opposed to coordinating and encouraging arguments between peers, PCAs are software systems designed to facilitate interactive dialogue by simulating human-like conversations and providing tailored feedback~\cite{yusuf2025pedagogical}. 
Existing research primarily focuses on using PCAs for tutoring, e.g., mathematical skills~\cite{cai2019mathbot}, language learning~\cite{divekar2021conversational}, argumentative writing~\cite{wambsganss2021arguetutor,wang2026cat}, or moderating collaborative learning~\cite{liu2024peergpt}. 
However, less is known about how PCAs could be designed to promote critical thinking during dialogical argumentation exercises, and especially how this compares to peer-to-peer interactions in the same exercise~\cite{tanprasert2024debate,brender2026arguing,brender2026more}. 
We still lack design research and comparative empirical evidence.
In particular, how does a PCA designed to take an opposing viewpoint and foster constructive disagreement affect students' critical thinking process and argumentation pattern during the exercise and perspective-taking compared to traditional peer-to-peer interactions.

To explore this question, we introduce \cooltitle, a personalised, interactive PCA designed to support peer-argumentation exercises by fostering constructive disagreement.
First, the \cooltitle\ system takes on a viewpoint that directly opposes the student (based on answers to an opinion survey).  
Then, building on the principle of interactive learning from the ICAP framework~\cite{chi2014icap}, \cooltitle\ engages in argumentative dialogue by prompting students to articulate arguments, respond to counterarguments that challenge their assumptions and co-construct meaning.
The overall experience is a sustained dialogue with a simulated peer, personalised to each student's stance to promote critical thinking through argumentation.

In a series of studies using \cooltitle, we investigate the following research questions:
\begin{description}
    \item[RQ1:] How might we design a PCA to effectively engage students in peer-argumentation exercises?
    \item[RQ2:] How does \cooltitle{}, an argumentation PCA, influence students' critical thinking behaviours compared to peer-to-peer argumentation exercises?
\end{description}

To address RQ1, we followed an iterative user-centred design process: 1) interviews with university students (N = 10) to prompt design requirements and inform an initial prototype; 2) a formative classroom study (N = 16) to evaluate and refine \cooltitle's argumentation strategies;
and 3) a pilot study (N = 23) to validate the refined system's support for constructive argumentative dialogue before the formal evaluation.
To approach RQ2, we conducted a controlled between-subjects experiment comparing \cooltitle{} to peer-only argumentation with 41 students randomly assigned to a condition.
The discussion transcripts were analysed for critical thinking indicators~\cite{facione1990critical} and argumentation patterns~\cite{budzynska2011IAT}.
We captured students' written arguments before and after the conversation and analysed to what extent participants adopted the opposing perspectives.  
Students also provided Likert ratings and comments on their subjective experience. 
The results show that \cooltitle\ 1) prompted more critical ``evaluation'' arguments (according to Facione's framework) but showed no significant difference in total critical thinking per utterance; 2) while stimulated more ``Challenging '', ``Disagreeing'', and ``Asserting'' argumentative moves of the students; 3) promoted more perspective uptake based on pre-post written arguments; and 4) was perceived as having less social presence.

This work makes three key contributions. 
First, we introduce \cooltitle, an LLM-based argumentation PCA that disagrees with the student to simulate peer-like argumentation dialogue to foster critical thinking of students. 
Second, we conduct an empirical study contrasting the interactions between a peer and an argumentative agent vs. a peer-only exercise, revealing that agents might stimulate more evaluation-oriented critical thinking acts while encouraging students to challenge and disagree more in comparison with a student peer.    
Lastly, through an iterative design process and comparative evaluation, we draw out design insights for future educational technologies and PCAs to support argumentation-based learning. 

%!TEX root = ../root.tex
\section{RELATED WORK}
\label{sec:Related work}

\subsection{Critical Thinking and Argumentation Exercises}
\label{subsec:related_work_ct}

Critical thinking is a central higher-order skill for students~\cite{Hitchcock2017}. 
For this research, we adopt the definition provided in the Delphi report based on Facione's critical thinking framework: ``we understand critical thinking to be purposeful,  self-regulatory judgment which results in interpretation, analysis, evaluation, and inference, as well as explanation of the evidential, conceptual,  methodological,  criteriological, or contextual considerations upon which that judgment is based'' \cite[p.2]{facione1990critical}. 
Critical thinking is characterized by six core skills: interpretation (the ability to comprehend and express the meaning of experiences and situations), analysis (the ability to identify relationships between statements to represent intent), evaluation (the ability to assess the credibility of statements), inference (the ability to identify elements to draw conclusions, form hypotheses, and consider relevant evidence to derive consequences), explanation (the ability to express and justify the result of one's reasoning), and self-regulation (the ability to monitor and reflect on one's cognitive processes and the quality of the reasoning)~\cite{facione1990critical}.

Such a complex and multi-dimensional skill is challenging to develop~\cite{trilling2015four}, while argumentation exercises offer a powerful pedagogical approach to practising critical thinking~\cite{rapanta2016argumentation,kuhn2015argumentation}.
One type of argumentation exercise involves arguing with peers and is known as a peer argumentation exercise.
In peer argumentation exercises, students construct claims, justify positions with evidence, evaluate counterarguments, and consider alternative perspectives~\cite{asterhan2016argumentation,baker2022arguing}.
These activities promote cognitive elaboration, reflection, and critical evaluation, while encouraging learners to refine their understanding through dialogue~\cite{kuhn2015argumentation,duschl2002supporting,van2016argumentation}. These processes are key aspects of critical thinking.

Structured peer argumentation exercises can also help learners revise misconceptions, deepen conceptual understanding, and transfer knowledge across contexts~\cite{siswanto2022infusing,iordanou2019learning}.
However, the effectiveness of peer argumentation exercises is often contingent on the quality of interaction.
For instance, learning gains can be undermined by a lack of epistemic tension (i.e., peers may not disagree) and mismatched skill levels~\cite{baker2022arguing}.  
Orchestrating high-quality peer argumentation is particularly difficult at scale: teachers cannot reliably form complementary pairs, classroom time is limited, and social dynamics may discourage dissent.
To mitigate such challenges, researchers have explored computer-supported collaborative learning and scaffolding tools to support and guide productive peer argumentation exercises.

\subsection{Computer-supported Peer Argumentation Exercises}
Collaborative argumentation systems (based on the field of computer-supported collaborative learning, or CSCL) are designed to scaffold peer argumentation with scripts in both online and face-to-face settings. 
In this context, scripts can be seen as computer-supported methods that scaffold argumentation-based learning.
For online argumentation with peers, Stegmann \textit{et al.}~\cite{stegmann2007facilitating} employed a dialectical cycle (argument–counterargument–integration) grounded in Toulmin’s argumentation schema to script collaborative discourse, showing that learners using this script outperformed peers without such structure in the formal quality of individual arguments and overall discourse. 
Vogel \textit{et al.}~\cite{vogel2022adaptable} investigated adaptable CSCL scripts in mathematical argumentation, allowing learners to choose their level of scaffolding. 
Their findings suggest that such adaptability particularly benefited students with stronger self‑regulation, who could tailor the guidance to their needs.
For face-to-face peer argumentation exercises, such as in-person classroom activities, Jermann and Dillenbourg~\cite{jermann1999analysis} proposed the ArgueGraph script, which visually represents learners’ initial opinion positions in a 2D coordinate frame to raise awareness of disagreement and pair students with maximal divergence for subsequent discussions. 
This approach has been shown to increase engagement in collaborative knowledge construction and foster critical thinking. 
While these tools effectively structure and support argumentative activities, few approaches enable dynamic, personalised argumentation experiences that simulate peer-like disagreement in the absence of a human partner---an opportunity that emerging AI-based tools can uniquely address.

\subsection{Pedagogical Conversational Agents for Argumentation Exercises}
\label{subsec:pca_arguegraph}
A relatively new approach to supporting argumentation exercises is the use of pedagogical conversational agents (PCAs). 
PCAs are software systems that support learning through interactive dialogue, often by simulating human-like conversational roles or providing personalised feedback~\cite{yusuf2025pedagogical}. 
Prior work has primarily focused on PCAs for instructional tutoring, such as guiding mathematical problem solving~\cite{cai2019mathbot} or delivering domain-specific content~\cite{schmitt2022conversational}.
In particular, for writing-based argumentation exercises, i.e., argumentative writing, a body of work has explored PCAs for scaffolding the writing process and providing feedback. For instance, ArgueTutor analyses written arguments and provides adaptive dialogic feedback, improving students' argumentative writing \cite{wambsganss2021arguetutor}. 
ImpactBot instead prompts reflection on overlooked consequences while users compose impact statements \cite{mukherjee2023impactbot}.

Recent advances in natural language processing, particularly the emergence of large language models (LLMs), have significantly expanded the dialogic capabilities of PCAs~\cite{shanahan2023role}. 
Nevertheless, to the best of our knowledge, there is still a lack of design knowledge and evaluations to inform the design of a PCA that serves as a peer argumentation partner.
Building on this, we propose \cooltitle, an LLM-driven PCA designed to foster students' critical thinking through peer argumentation exercises by presenting opposing views, prompting counterarguments, and encouraging reflection.
Beyond educational settings, closely related work by \citet{tanprasert2024debate} explored the use of debating chatbots to counter filter bubbles on online video platforms.
Our work differs by focusing on simulating peer-like argumentation exercises in educational settings, rather than mitigating bias after users watch online videos.
More importantly, we aim to provide empirical evidence of how students' thinking and argumentation patterns differ when arguing with a PCA versus a human peer, addressing a gap in existing research.

\subsection{Designing Disagreement in Argumentation Exercises - ArgueGraph Script}
\label{subsec:related_work_arguegraph}
A central design challenge in implementing such an argumentation PCA is how to initialise the agent’s argumentative stance in a way that meaningfully prompts disagreement. 
To address this, we draw on the aforementioned ArgueGraph script~\cite{jermann1999analysis}, which visualises students’ initial responses to multiple-choice questions and pairs those with divergent answers. 
This scripting approach promotes constructive disagreement by design. 
Adopting the ArgueGraph script allows us to customise the agent's stance to maximise disagreement with the student's initial response.
Therefore, in this work, we integrated \cooltitle\ into the ArgueGraph activity. 
By simulating a peer holding a calculated opposing stance, \cooltitle\ addresses limitations in peer availability and variations in the quality of arguments provided by human partners, while preserving the structured benefits of ArgueGraph. 
This enables us to investigate how PCAs can be designed to support scalable, personalised peer argumentation grounded in pedagogical scripting.

%!TEX root = ../root.tex
\section{SYSTEM DESIGN AND IMPLEMENTATION}

\subsection{Iterative Design Through Interviews and Two Pilot Studies}
To design \cooltitle\ to engage students effectively in peer argumentation exercises, we followed a three-stage, iterative user-centred design process.
First, we conducted semi-structured interviews with university students ($N = 10$) to identify their expectations, needs, and challenges regarding pedagogical conversational agents as peer-argumentation partners. 
For example, students wanted opportunities to practise peer argumentation beyond the classroom and therefore expected a digital argumentation PCA that would be available regardless of time or location.
Beyond accessibility, they also emphasised the importance of a partner that consistently presents counterarguments, in line with Section~\ref{subsec:pca_arguegraph}.
We used the resulting requirements to develop an initial prototype.
Next, we conducted a formative classroom pilot ($N = 16$) comparing collaborative and competitive argumentation styles to examine how each shaped students' engagement and interaction experience.
The collaborative agent was supportive by design but sometimes insufficiently challenging, whereas the competitive agent promoted longer student discourse but was sometimes perceived as overly adversarial.\footnote{The methods and results of these two formative studies are detailed in prior work~\cite{wang2026arguemate}.}
Collectively, the interviews and formative pilot yielded three design goals (DGs):
\begin{description}
    \item[DG1:] An argumentation agent should consistently challenge students by posing counterarguments and encouraging them to critically engage with their arguments.
    \item[DG2:] An argumentation agent should balance collaborative moves (supportive and open-minded) with competitive moves (direct and challenging), sustaining constructive disagreement without becoming overly agreeable or adversarial.
    \item[DG3:] An effective argumentation agent platform should include a reflection activity that highlights points of agreement and disagreement with the agent and helps students think critically about their positions.
\end{description}

Specifically, DG1 also draws on accounts of argumentation-based learning grounded in cognitive-conflict theory: confronting learners with divergent perspectives can prompt them to articulate and coordinate competing viewpoints, although conflict alone does not guarantee conceptual change~\cite{kang2004reexamining,jermann2003elaborating}.
DG2 is primarily informed by the formative classroom pilot study.
DG3 aligns with ArgueGraph's post-discussion synthesis phase, in which learners revisit and write down final arguments following dialogical engagement~\cite{jermann1999analysis}.
Guided by these goals, we implemented the final version of \cooltitle\ as a multi-agent argumentation PCA system that holds a stance opposed to the student's and adopts a balanced argumentation style.
Finally, we piloted the final system design with students ($N = 23$) during an approximately 20-minute exercise session in the course \textit{Digital Education} at our university.
Our team's manual review classified 87\% of the resulting dialogue as constructive argumentation, providing preliminary confidence that the refined design supported constructive exchanges in this classroom context.

\subsection{User Interaction with \cooltitle}
\label{subsec:arguemate_interaction}

\begin{figure*}[!tbh]
    \centering
    \includegraphics[width=\linewidth]{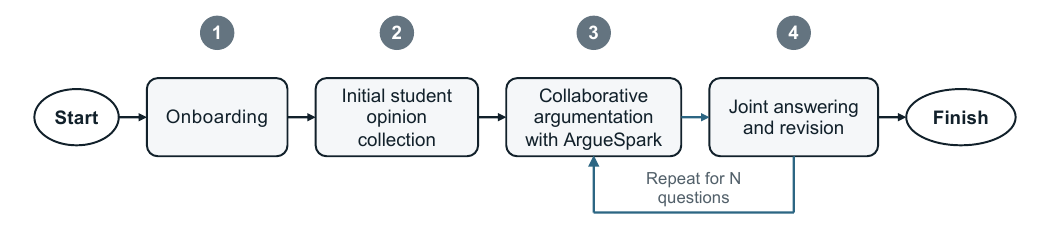}
    \caption{Four-phase student interaction flow with \cooltitle, based on the ArgueGraph script: (1) onboarding introduces the activity; (2) students answer multiple-choice questions and justify their choices, establishing initial positions used to determine the agent's opposing stance; (3) students discuss each question with the agent, working towards a shared answer; and (4) students read a discussion summary, accept or reject the agent's proposed answer, and revise their arguments. The return arrow indicates that Phases 3 and 4 repeat for each subsequent question.}
    \label{fig:user_flow}
    \Description{A left-to-right flowchart connects Start, four numbered phases, and Finish. The phases are onboarding, initial student opinion collection, collaborative argumentation with ArgueSpark, and joint answering and revision. A return arrow from the fourth phase to the third repeats discussion and revision for each question.}
\end{figure*}

\begin{figure*}[!tbh]
    \centering
    \includegraphics[width=0.9\linewidth]{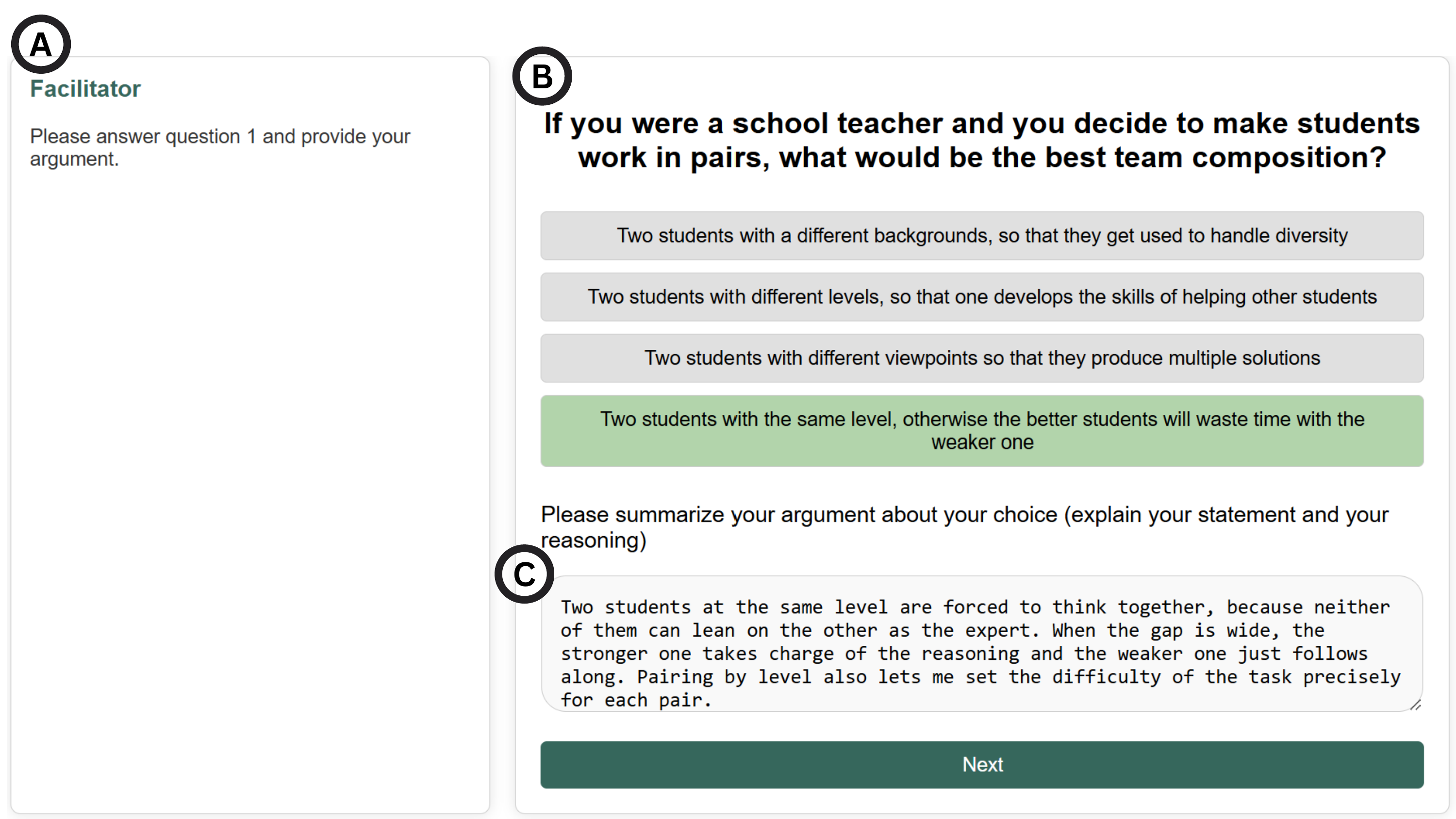}
    \caption{Phase 2: Initial Student Opinion Collection. The facilitator panel (A) provides instructions; the student selects an option (B) and writes an argument for it (C). These responses are used to set \cooltitle{}'s counter-stance or to pair students (DG1).}
    \label{fig:phase_2}
    \Description{Screenshot of the initial opinion interface. Instructions appear in the left facilitator panel (A). On the right, a question about pairing school students offers four choices (B), with same-level pairing selected. Below, a text field (C) contains the student's justification, followed by a Next button.}
\end{figure*}

\begin{figure*}[!tbh]
    \centering
    \includegraphics[width=0.9\linewidth]{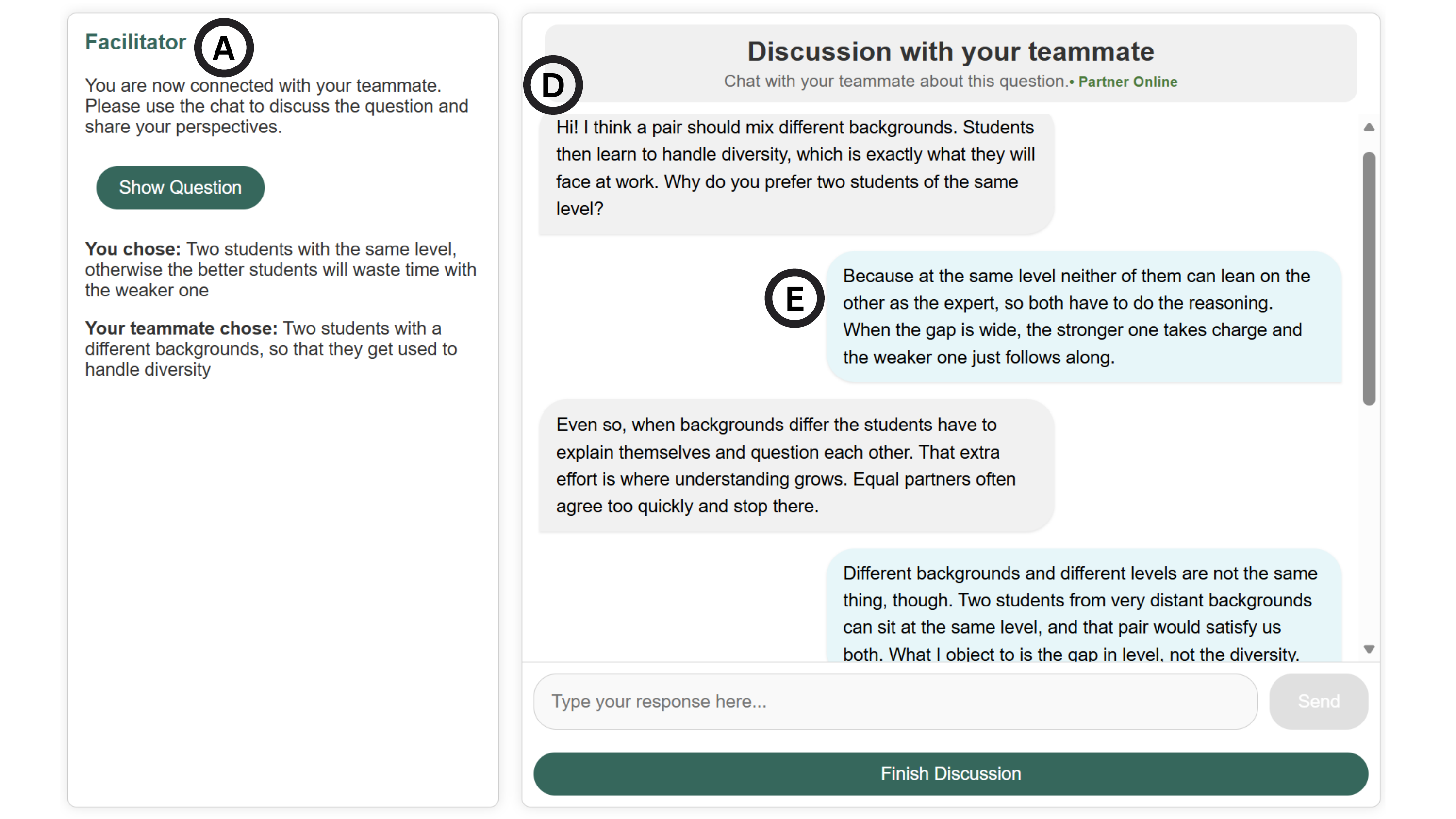}
    \caption{Phase 3: Collaborative Argumentation. The side panel (A) displays both stances; the student and \cooltitle{} argue in the chat (D, E). \cooltitle{} holds an opposing position (DG1) in a challenging but collaborative style (DG2).}
    \label{fig:phase_3}
    \Description{Screenshot of the argumentation interface. The left panel (A) shows the student's same-level pairing choice and the agent's different-backgrounds choice. On the right, agent messages (D) and student replies (E) debate these positions in alternating chat bubbles. A message field, Send button, and Finish Discussion button appear below.}
\end{figure*}

\begin{figure*}[!tbh]
    \centering
    \includegraphics[width=0.8\linewidth]{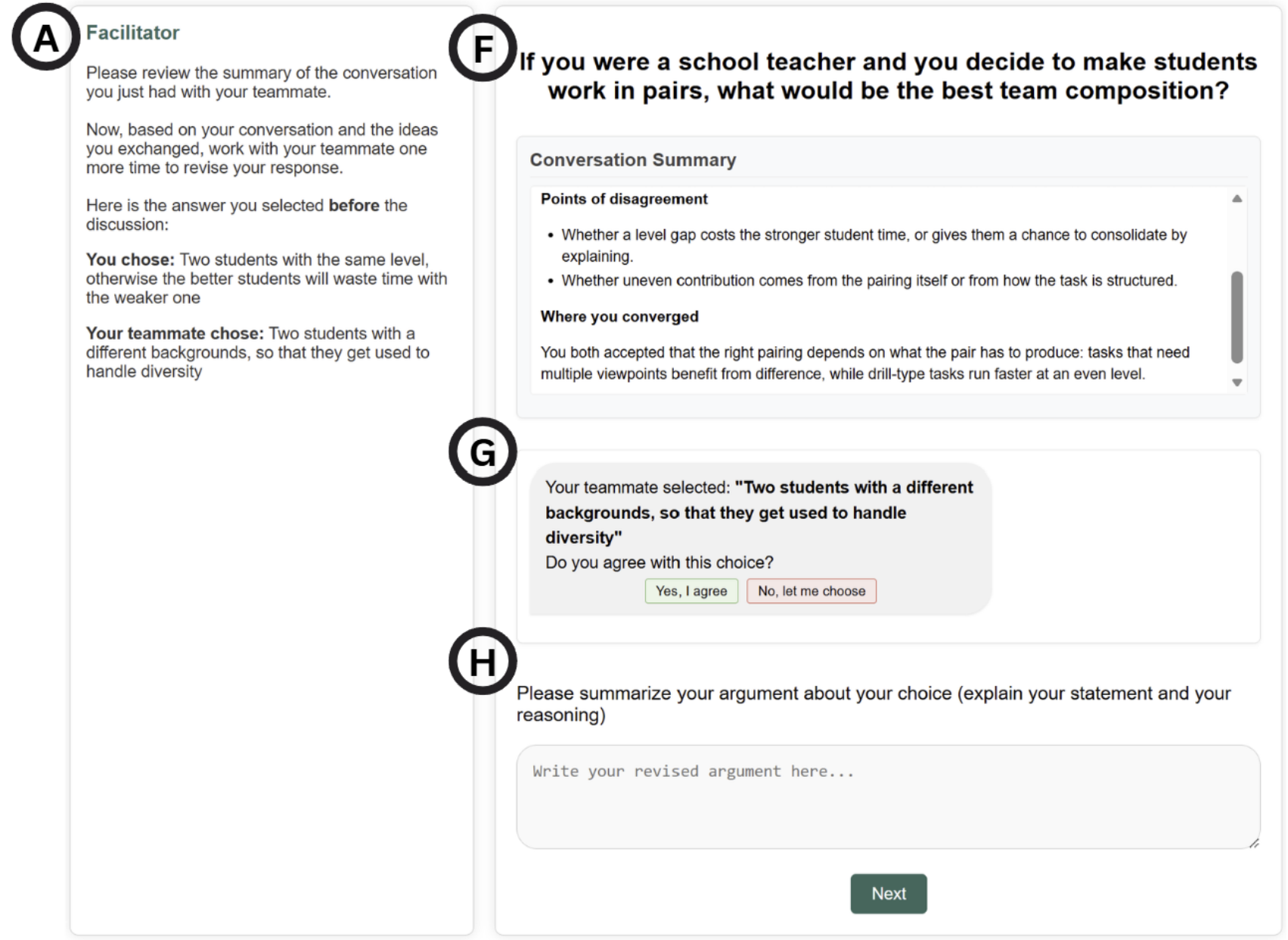}
    \caption{Phase 4: Joint Answering and Revision. A generated summary of the dialogue (F) highlights disagreements and convergences (DG3). The student accepts or rejects the teammate's answer (G) and writes a revised argument (H).}
    \label{fig:phase_4}
    \Description{Screenshot of the revision interface. The left panel (A) recalls both initial choices. On the right, a scrollable summary (F) separates disagreements from points of convergence. Below it, the student can accept the teammate's proposed answer or choose another (G), enter a revised argument (H), and select Next.}
\end{figure*}

As outlined in Section~\ref{subsec:related_work_arguegraph}, the interaction with \cooltitle\ is based on the ArgueGraph script,\footnote{\url{https://edutechwiki.unige.ch/en/ArgueGraph_Script}} which organises peer argumentation exercises in which paired students discuss $N$ multiple-choice questions. The collaborative argumentation interaction unfolds through the following four phases, as shown in Figure~\ref{fig:user_flow}:

\begin{itemize}
    \item \textbf{Phase 1: Onboarding.} Students arrive at a welcome page with a short overview and instructions.
    \item \textbf{Phase 2: Initial Student Opinion Collection.} Students answer $N$ multiple-choice questions and write an argument to justify each choice using the interface shown in Figure~\ref{fig:phase_2}. These answers determine the stance of \cooltitle: the option farthest from the student's choice is selected (see Section~\ref{subsec:implementation}).
    \item \textbf{Phase 3: Collaborative Argumentation with \cooltitle.} Based on the student's initial stance, \cooltitle\ presents a well-reasoned opposing viewpoint and argues with the student. Through dialogical argumentation, they try to reach a shared answer regarding the subject as a team (see Figure~\ref{fig:phase_3}).
    \item \textbf{Phase 4: Joint Answering and Revision.} After the argumentation dialogue, the student is presented with a summary of the discussion and prompted to agree or disagree with the proposal of \cooltitle\ (see Figure~\ref{fig:phase_4}). If they do not reach a joint answer, the student is guided to re-answer the multiple-choice question. In the end, the student needs to provide a revised argument.
\end{itemize}
As shown in Figure~\ref{fig:user_flow}, Phases 3 and 4 are repeated for each question. 

\subsection{Technical Implementation}
\label{subsec:implementation}
\begin{figure*}[!tbh]
    \centering
    \includegraphics[width=\linewidth]{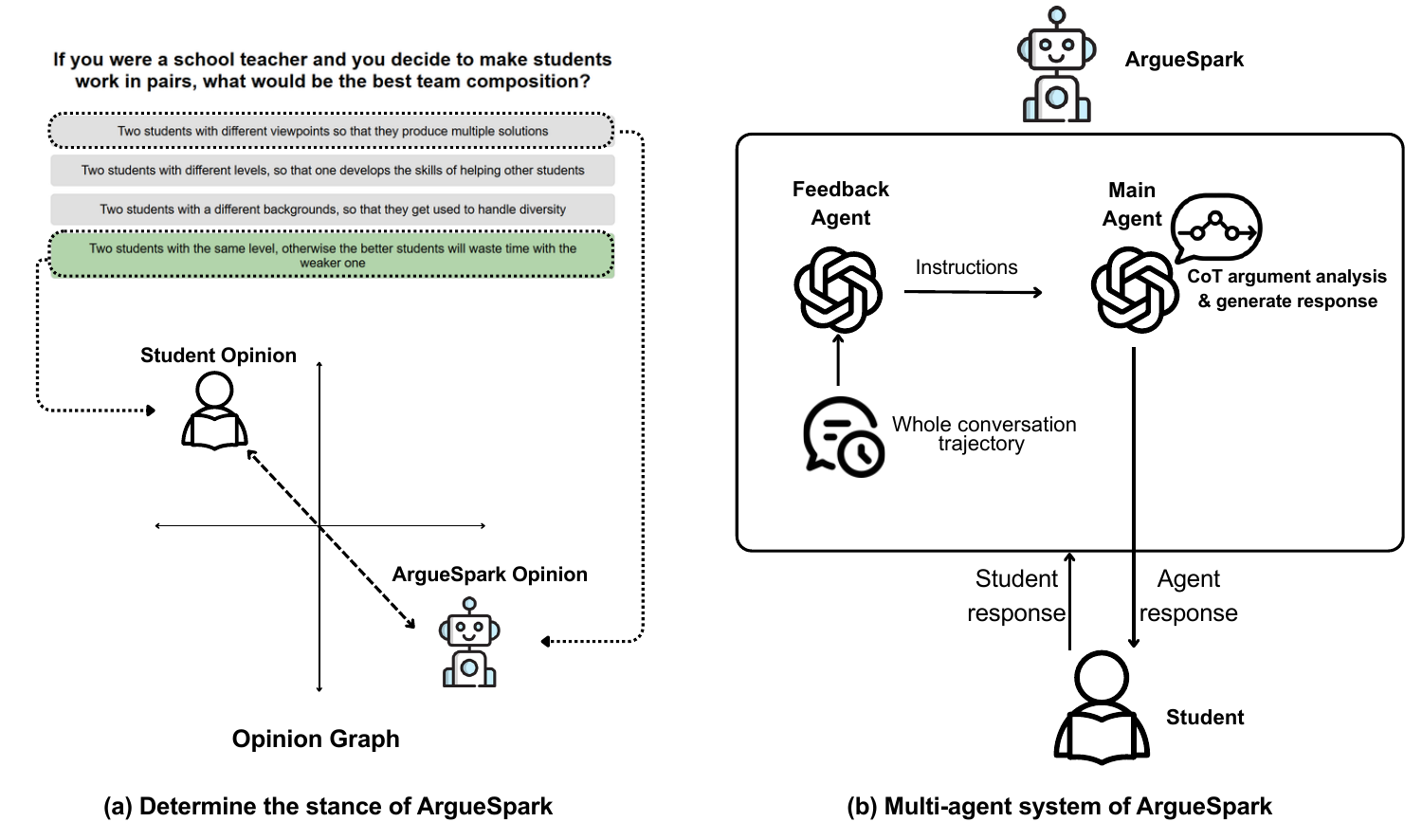}
    \caption{Personalised stance selection and multi-agent architecture of \cooltitle{}. (a) For each question, the agent adopts the answer option farthest from the student's choice in a two-dimensional opinion space. (b) A feedback agent analyses the conversation and provides instructions to the main agent, which uses this guidance and the recent dialogue history to generate responses that sustain constructive disagreement with the student.}
    \label{fig:message-generation-schema}
    \Description{Two-panel diagram of stance selection and agent coordination. Panel (a) maps answer choices to student and ArgueSpark positions on opposite sides of an opinion graph. Panel (b) shows conversation history feeding a feedback agent, which sends instructions to the main agent. The main agent analyses arguments and exchanges responses with the student.}
\end{figure*}

To support personalised and productive peer-argumentation,
we designed and implemented an LLM-based multi-agent system that prompts \cooltitle\ to act as a peer in argumentation. The system includes one main agent and one feedback agent, as shown in Figure~\ref{fig:message-generation-schema}.
Specifically, the main agent directly interacts with the student based on the dialogue history and instructions from the feedback agent, both of which are combined in a chain-of-thought prompt. 
The feedback agent analyses conversation dynamics, argumentative quality, and engagement patterns and gives instructions to the main agent. 
This two-agent design is crucial because it allows for a separation of concerns: the main agent focuses on generating a coherent and contextually relevant response for the immediate turn. In contrast, the feedback agent performs a high-level analysis of the conversation's trajectory. By evaluating aspects like argumentative quality and student engagement, the feedback agent acts as a strategic guide.
We used OpenAI's \textit{o4-mini} for the main agent, chosen for its strong reasoning capabilities, and \textit{gpt-4.1} for the internal feedback agent, chosen for its ability to understand context.\footnote{These were the latest models available at the time of the study.}
The argumentation summary in Phase 4 is generated by an independent agent powered by \textit{gpt-4.1}.
The prompts for the main agent and feedback agent can be found in Appendix~\ref{app:system_prompts}.
The interface for interacting with \cooltitle\ is implemented as a web application for easy access and scalability.
The frontend is developed using React, providing a dynamic and responsive chat interface, while the Node.js backend is implemented as a REST API.

\paragraph{Defining \cooltitle’s Counter-Position}
The ArgueGraph~\cite{jermann1999analysis} script includes an algorithm that maps students' answers to multiple-choice questions to a position on the opinion graph (see the left diagram in Figure~\ref{fig:message-generation-schema}).
Specifically, each answer option is assigned fixed coordinates representing its position in a 2D opinion space.
Using this encoding of student opinions, we customised the stance of \cooltitle\ by selecting the option farthest from the student's choice for each question, maximising disagreement and fostering cognitive conflict, which are conducive to learning.

%!TEX root = ../root.tex

\section{EXPERIMENT}
To explore how \cooltitle{} influence students' critical thinking behaviours compared to peer-to-peer argumentation exercises (RQ2),
we employed a between-subjects study design to compare two conditions: students paired with \cooltitle\ (denoted as \cooltitle\ condition) versus students paired with a peer (denoted as P2P condition).

\subsection{Peer-to-Peer Condition}
To ensure parity between the conditions, we operationalise the P2P condition using the same user interface and side-panel instructions as in the \cooltitle\ condition. Both conditions also provide a post-task summary in Phase 4.
For student pairing, we follow the ArgueGraph script~\cite{jermann1999analysis}, similar to the approach used to define the agent's counter-position. 
After collecting all students' multiple-choice question (MCQ) responses in Phase 2, the platform pairs students in the opinion graph by maximising the average distance between them, thereby promoting cognitive conflict within each dyad (see the details in Appendix~\ref{app:arguegraph-algorithm}).
As noted in Section~\ref{subsec:arguemate_interaction}, \cooltitle\ is designed to propose a solution in Phase 4 (Joint Answering).
Correspondingly, in the P2P condition, the system allows one student to propose a solution and request the other's agreement, ensuring comparability across conditions.

\subsection{Participants}
We recruited 41 students from the authors' university (21 women, 20 men; mean age = 22.30 years, SD = 2.36) to participate in our study.\footnote{The study has received ethical approval from the Human Research Ethics Committee of EPFL.} 
Students were randomly assigned to either the \cooltitle\ condition (n = 21), where they engaged in argumentation with an AI agent, or the peer-to-peer condition (n = 20), where they debated with another participant. 
Gender and age distribution were balanced across conditions.
They were recruited from the internal advertising website, and all sessions were conducted online.
All participants provided informed consent and received compensation of 13\$ for their participation.

\subsection{Experiment Procedures}
Both conditions followed the same interaction flow, as shown in Figure~\ref{fig:user_flow}.
Each experimental session proceeded as follows: (1) students joined a Zoom call, during which the facilitator briefly introduced the experimental procedure; (2) the facilitator shared a link to our \cooltitle\ platform, where students completed Phases 1 and 2 (see Figure~\ref{fig:phase_2}); (3) the platform formed student dyads (in the P2P condition) or customising the stance of the \cooltitle\ (in the \cooltitle\ condition) in the background, after which students proceeded to Phases 3 and 4; and (4) students completed a Qualtrics survey, accessed through an external link, to provide subject feedback. 
The argumentation exercise included two questions, which are presented in Appendix~\ref{app:discuss_questions} and Figure~\ref{fig:message-generation-schema}.
These questions were adapted from the learning sciences course at our university in which the same ArgueGraph activity was used.
Students who had taken this course were excluded from the study to avoid potential carryover effects.
In the end, we conducted two sessions per condition, each lasting approximately 35--40 minutes.

\subsection{Measures}
\label{subsec:measures}
To quantitatively understand the difference in argumentative interaction between the two conditions, besides interaction logs and survey responses, we qualitatively coded the students' discourse and pre-post discussion written arguments. 
\subsubsection{Discourse Measures}
We analysed the transcripts of the argumentation exercises and deductively coded each student's utterance (i.e., message) using the methods described below. 
For each exercise, we also measured behavioural engagement using the number of words, messages, and argumentative moves students produced during the discourse.

\paragraph{\textbf{Critical Thinking Acts.}}

\begin{table*}[t]
  \caption{Critical Thinking Acts Codebook based  on Facione’s Framework~\cite{facione1990critical}}
  \label{tab:critical-thinking-codebook}
    \Description{A three-column codebook lists code names, definitions, and example student statements. Six rows cover interpretation, analysis, evaluation, inference, explanation, and self-regulation, distinguishing how students clarify meaning, examine arguments, assess claims, draw conclusions, justify reasoning, and reconsider their own thinking.}
  \centering
  \small
  \renewcommand{\arraystretch}{1.15}
  \begin{tabularx}{\textwidth}{
    @{}
    >{\raggedright\arraybackslash}p{0.14\textwidth}
    >{\raggedright\arraybackslash}p{0.34\textwidth}
    >{\raggedright\arraybackslash}X
    @{}
  }
    \toprule
    \textbf{Code name} &
    \textbf{Definition} &
    \textbf{Example from the dataset} \\
    \midrule

    Interpretation &
    Categorises information, decodes its significance or intent, or
    paraphrases, defines, distinguishes, or clarifies its meaning. &
    \emph{``In a respectful debate, feedback is meant to help you improve.''}  \\
    \addlinespace[2pt]

    Analysis &
    Examines ideas and the relationships among claims, reasons,
    assumptions, or components; compares positions or identifies the
    structure of an argument. &
    \emph{``\ldots{} it depends if we want what is best for the solution
    of a problem or what is best for the students themselves.''} \\
    \addlinespace[2pt]

    Evaluation &
    Assesses the credibility, relevance, acceptability, evidential
    quality, or logical strength of a claim or argument, including a
    reasoned challenge or objection. &
    \emph{``\ldots{} the issue \ldots{} is these children are really young
    and \ldots{} when student 1 is `better' than student 2, he/she can
    bully or manipulate the other one.''} \\
    \addlinespace[2pt]

    Inference &
    Predicts consequences, or draws a
    conclusion from available information or reasons. &
    \emph{``They should \ldots{} calm down and spend some time alone each,
    then get back to work together, assess what went wrong \ldots{},
    gather all their pros and cons, then achieve a middle ground suiting
    everyone.''} \\
    \addlinespace[2pt]

    Explanation &
    States a reasoned result, supplies reasons for a claim, justifies a
    procedure or judgment, or presents and defends an argument. &
    \emph{``This way, A would sharpen his knowledge, as it is always
    harder to explain what [one] already knows.''} \\
    \addlinespace[2pt]

    Self-regulation &
    Explicitly examines, monitors, validates, revises, or corrects the
    speaker's own reasoning, assumptions, bias, knowledge, or conclusion. &
    \emph{``I guess I was not thinking about how young the students are.
    I was thinking more about my age where I have struggled a lot with
    working in pairs \ldots{}''} \\
    \bottomrule
  \end{tabularx}
\end{table*}
Following Facione's framework~\cite{facione1990critical,liu2026perspectra}, we coded each student utterance for one or more critical thinking acts, which has been commonly adopted for discourse analysis to measure the critical thinking process~\cite{liu2026perspectra,tanprasert2024debate}.
The six acts were \textit{interpretation} (clarifying meaning or identifying the issue), \textit{analysis} (examining relationships, assumptions, or contrasts), \textit{evaluation} (assessing the credibility or strength of a claim), \textit{inference} (deriving a conclusion, alternative, or implication), \textit{explanation} (articulating reasons, evidence, or justification), and \textit{self-regulation} (examining or revising one's own reasoning).
We report both the total number of critical-thinking acts and the frequency of each act relative to the amount of student-authored discourse.

\paragraph{\textbf{Argumentation Moves}}
To quantitatively evaluate the student argumentation discourse in Phase 3, we coded all student discourse using an established coding scheme for argumentation moves, namely, segmenting into Argumentative Discourse Units (ADUs) grounded in Inference Anchoring Theory (IAT)~\cite{budzynska2011IAT}. 
The moves were \textit{arguing}, \textit{asserting}, \textit{agreeing}, \textit{disagreeing}, \textit{pure questioning}, \textit{challenging}, \textit{restating}, and \textit{assertive questioning}.
The complete codebook and examples are provided in Appendix~\ref{app:adu_discourse_codebook}

Two researchers independently coded 20\% of the discourse corpus and resolved disagreements through discussion to establish ground truth reference annotations.
We iteratively refined two LLM-based coding pipelines using Claude Sonnet~4.5, one for each coding scheme, by comparing their outputs against these reference annotations.
Agreement with the reference annotations reached Krippendorff's $\alpha = 0.832$ for critical-thinking acts and $\alpha = 0.801$ for argumentation moves.
The final pipelines coded the remaining 80\% of the discourse corpus.

\subsubsection{Written-Argument Measures}

Following the knowledge-flow analysis of the ArgueGraph activity~\cite{jermann1999analysis}, we decomposed each written argument into idea units and traced each post-discussion idea to the participant's pre-discussion argument, the partner's contributions during the discussion, or neither source.
Here, we denote \textit{partner} as either the paired student or \cooltitle, depending on the condition.

We classified a post-discussion argument as \textit{unchanged} when it retained ideas from the pre-discussion argument without incorporating a traceable partner idea.
We classified it as \textit{union} when it retained at least one pre-discussion idea and incorporated at least one idea traceable to the partner.
We classified it as \textit{replacement} when it incorporated at least one idea traceable to the partner but retained no idea from the pre-discussion argument.
All remaining cases, including arguments containing only ideas that could not be traced to either the pre-discussion argument or the discussion, were counted as others.

One researcher coded 20\% of the matched pre- and post-discussion written-argument pairs to establish ground-truth reference annotations.
We iteratively refined one LLM-based coding pipeline using Claude Sonnet~4.5 by comparing its outputs against these reference annotations.
Agreement with the reference annotations reached Krippendorff's 
$\alpha = .83$.
The final pipeline coded the remaining 80\% of the written-argument pairs.

\subsubsection{Subjective Measures}

In addition, we conducted a post-study survey to measure the following aspects of the argumentation interaction in the two conditions:
\begin{itemize}
\item \textit{Germane cognitive load} ($\omega$ = 0.73): To evaluate the cognitive effort arising during the argumentation, we employed five items from the instrument by Krieglstein \textit{et al.}~\cite{krieglstein2023germanecognitiveload}, rated on a 7-point Likert scale, from 1 (="strongly disagree") to 7 (="strongly agree").
\item \textit{Social presence} ($\omega$ = 0.85): To assess the perceived authenticity and responsiveness of the paired peer (i.e., a real student or \cooltitle{}), particularly relevant for the \cooltitle\ condition, perceived social presence was measured with five items from the instrument \cite{kumar2006socialpresence} on a 7-point Likert-scale, from 1 (="strongly disagree") to 7 (="strongly agree").
\item \textit{Satisfaction} ($\omega$ = 0.92): The overall experience quality and willingness to use the system again, understood as satisfaction, was assessed with seven items from the instrument \cite{lund2001satisfaction} on a 7-point Likert-scale, from 1 (="strongly disagree") to 7 (="strongly agree").
\item \textit{Domain Self-efficacy} ($\omega$ = 0.762): Participants' confidence in articulating and defending their positions was measured with five items based on the instrument \cite{chen2001selfefficacy} on a 5-point scale, from 1 (="not at all confident") to 5 (="extremely confident").
\end{itemize}
McDonald's omega ($\omega$) coefficients were calculated after data collection to assess the internal consistency of each scale.

\subsection{Data Analysis}
The analytic sample comprised 82 student-level discourse records and 82 matched pairs of pre- and post-discussion arguments from 41 students.
We fitted a Generalised Linear Mixed-effects Model (GLMM) to account for the two exercises completed by each participant and the dependence between students who interacted in the same group.
All models included condition (\cooltitle\ vs. P2P) as the fixed effect, with random intercepts for participant and group identifier.
The group identifier represented a human--human dyad in the P2P condition and a student--agent pair in the \cooltitle\ condition.

We analysed overdispersed count outcomes, including words, messages, and ADUs, using a negative binomial GLMM with a log link.
For category-specific critical-thinking acts and argumentation moves, we modelled their rates using the total number of student utterances as an exposure term, thereby separating discourse composition from discourse volume.
For the questionnaire scales, which were measured once per participant, we fitted GLMMs with condition as a fixed effect and group identifier as a random intercept.

For every model, we report the estimated condition contrast, its 95\% confidence interval, the corresponding effect size, and the exact two-sided $p$-value.
We used $\alpha = .05$ as the decision threshold.
Analyses were conducted in R using \textit{glmmTMB} package.

\subsection{Manipulation Check}
We examined whether the two conditions began with comparable levels of disagreement using the same initial-opinion distance used by the ArgueGraph algorithm, defined as the Euclidean distance between the two partners' positions on the two-dimensional opinion map.
Initial-opinion distance was $M = 5.20$ ($SD = 0.50$) in the \cooltitle\ condition ($n = 21$) and $M = 4.99$ ($SD = 0.83$) in the P2P condition ($n = 20$). An independent  $t$-test indicated that this difference was not statistically significant, $t(39) = 0.99$, $p = .329$, Cohen's $d = 0.31$.

We also examined age and gender distributions across the randomised conditions.
Participants' ages were $M = 22.60$ ($SD = 2.65$) in the \cooltitle\ condition and $M = 22.02$ ($SD = 2.03$) in the P2P condition, with $t(39) = 0.78$, $p = .443$.
A two-sided Fisher's exact test indicated no significant difference in gender composition between conditions ($p = .350$).

%!TEX root = ../root.tex
\section{RESULTS}
To understand how argumentation exercises with \cooltitle{} differ from those in peer-only groups (RQ2), in this section we present our findings by investigating
1) how students' critical thinking patterns differ during dialogic argumentation between the two conditions (see Section~\ref{subsec:res_ct}); 2) how students' argumentation patterns differ between the two conditions (see Section~\ref{subsec:res_adus}); 3) how students' behavioural engagement differs between the two conditions (see Section~\ref{subsec:res_eng});
4) how the two argumentation conditions influence students' perspective taking (Section~\ref{subsec:rec_arguments}); and 5) how students perceive \cooltitle{} differently from a student peer in argumentation exercises (Section~\ref{subsec:res_feedback}).

\subsection{Critical Thinking Patterns}
\label{subsec:res_ct}
\begin{figure*}[t]
  \centering
  \includegraphics[width=\linewidth]{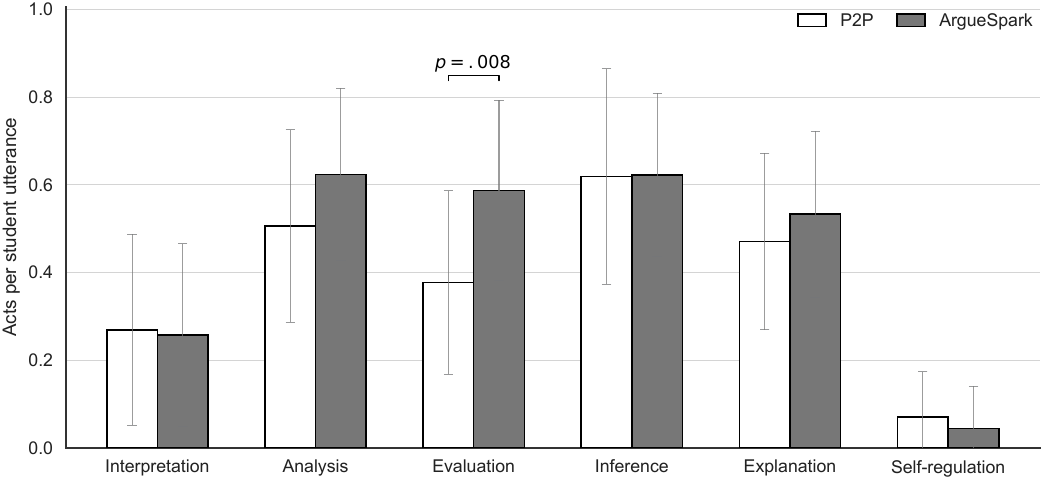}
  \caption{Critical-thinking acts per student utterance in the P2P and
  \cooltitle{} conditions. We found that \cooltitle\ prompts more critical-thinking acts of the evaluation type, while the overall rate of critical-thinking acts did not differ significantly between conditions.}
  \Description{Full-width grouped grayscale bar chart comparing mean
  critical-thinking acts per analysis message between P2P and \cooltitle{} for
  interpretation, analysis, evaluation, inference, explanation, and
  self-regulation.}
  \label{fig:message-normalized-critical-thinking}
\end{figure*}

Across the six dimensions of critical thinking outlined in Table~\ref{tab:critical-thinking-codebook}, the total number of critical-thinking acts per student message was $M = 2.31$ ($SD = 0.77$) in P2P and $M = 2.67$ ($SD = 0.60$) in \cooltitle{}.
There was no significant difference between conditions, although the average value was higher in the \cooltitle{} condition, $b = 0.14$, $SE = 0.10$, $z = 1.36$, $p = .172$, $IRR = 1.15$, 95\% CI $[0.94, 1.40]$.
Figure~\ref{fig:message-normalized-critical-thinking} shows the six individual codes. 
\textit{Evaluation} was the only act that differed significantly by condition: its rate was 57\% higher with \cooltitle{} ($M = 0.59$, $SD = 0.21$) than with P2P ($M = 0.38$, $SD = 0.21$), $b = 0.45$, $SE = 0.17$, $z = 2.64$, $p = .008$, $IRR = 1.57$, 95\% CI $[1.12, 2.19]$.

\textit{Analysis} and \textit{Explanation} were descriptively more frequent with \cooltitle{}, but neither difference was significant. 
\textit{Analysis} was $M = 0.51$ ($SD = 0.22$) in P2P and $M = 0.62$ ($SD = 0.20$) with \cooltitle{} ($IRR = 1.18$, 95\% CI $[0.88, 1.58]$, $p = .281$), 
while \textit{Explanation} was $M = 0.47$ ($SD = 0.20$) and $M = 0.53$ ($SD = 0.19$), respectively ($IRR = 1.12$, 95\% CI $[0.82, 1.53]$, $p = .483$). 
\textit{Self-Regulation} was descriptively less frequent with \cooltitle{} ($M = 0.04$, $SD = 0.10$) than with P2P ($M = 0.07$, $SD = 0.10$), but this difference was also not significant ($IRR = 0.68$, 95\% CI $[0.23, 1.99]$, $p = .478$). 
\textit{Interpretation} was nearly identical across \cooltitle{} ($M = 0.26$, $SD = 0.21$) and P2P ($M = 0.27$, $SD = 0.22$; $IRR = 0.92$, 95\% CI $[0.55, 1.55]$, $p = .760$), as was \textit{Inference} ($M = 0.62$ in both conditions; $IRR = 0.97$, 95\% CI $[0.73, 1.28]$, $p = .819$). 
Overall, these findings suggest that \cooltitle{} shifted the composition of students' critical-thinking activity---selectively prompting more \textit{Evaluation}---without increasing its overall frequency.

\subsection{Argumentation Patterns}
\label{subsec:res_adus}

\begin{figure*}[t]
  \centering
  \includegraphics[width=\textwidth]{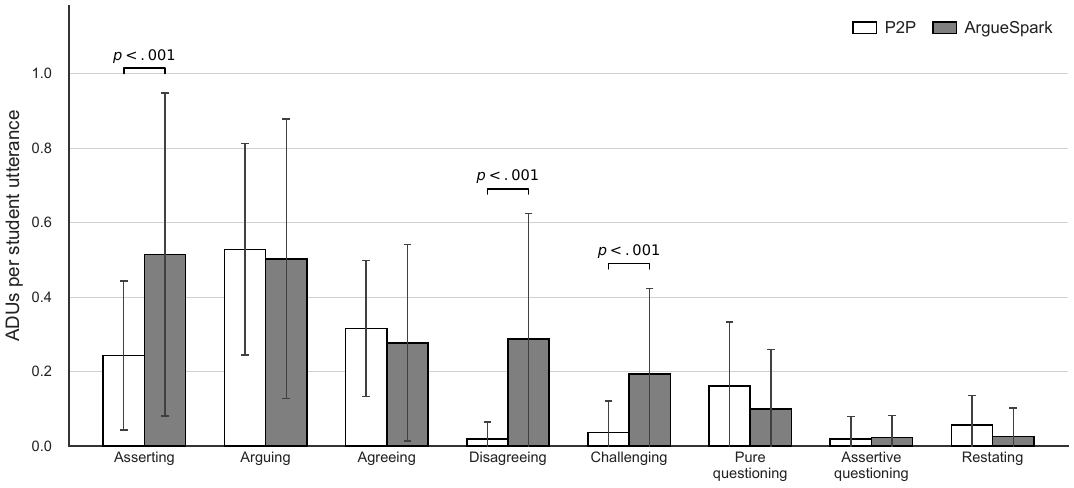}
  \caption{Argumentation moves per student utterance in the P2P and \cooltitle{} conditions.
  We found that \cooltitle{} led to more asserting, disagreeing and challenging argumentation moves. }
  \Description{A grouped bar chart compares P2P and \cooltitle{} across eight ADU types.
  \cooltitle{} has significantly higher message-normalized rates of asserting, disagreeing,
  and challenging; the remaining category-level contrasts are not significant.}
  \label{fig:message-normalized-adus}
\end{figure*}

Analysis of the coded student discourse showed that the rate of argumentation moves per student utterance was 35\% higher with \cooltitle{} ($M = 1.92$, $SD = 0.60$) than with P2P ($M = 1.38$, $SD = 0.44$), $b = 0.30$, $SE = 0.08$, $z = 3.60$, $p < .001$, $IRR = 1.35$, 95\% CI $[1.14, 1.58]$ (see Figure~\ref{fig:message-normalized-adus}).
Three argumentation moves were significantly more frequent with \cooltitle{}:
\begin{itemize}
    \item \textit{Asserting} occurred at 2.20 times the P2P rate ($M = 0.51$, $SD = 0.43$ vs. $M = 0.24$, $SD = 0.20$), $b = 0.79$, $SE = 0.22$, $z = 3.61$, $p < .001$, $IRR = 2.20$, 95\% CI $[1.43, 3.37]$.
    \item \textit{Disagreeing} occurred at 11.51 times the P2P rate ($M = 0.29$, $SD = 0.34$ vs. $M = 0.02$, $SD = 0.05$), $b = 2.44$, $SE = 0.48$, $z = 5.10$, $p < .001$, $IRR = 11.51$, 95\% CI $[4.50, 29.40]$. 
    \item \textit{Challenging} occurred at 5.91 times the P2P rate ($M = 0.19$, $SD = 0.23$ vs. $M = 0.04$, $SD = 0.08$), $b = 1.78$, $SE = 0.43$, $z = 4.12$, $p < .001$, $IRR = 5.91$, 95\% CI $[2.54, 13.77]$.
\end{itemize}

No significant condition differences were observed for \textit{Arguing}, \textit{Agreeing}, \textit{Pure Questioning}, \textit{Assertive Questioning}, or \textit{Restating}. 
Overall, these findings suggest that \cooltitle{} prompted a more explicitly assertive and oppositional response pattern.
Appendix Table~\ref{tab:adu-full-results} reports the complete model results.

\subsection{Behavioural Engagement}
\label{subsec:res_eng}
To examine whether student engagement differed between the \cooltitle{} and P2P conditions, we first assessed behavioural indicators of engagement by measuring the number of messages and words students produced during each discussion.
Students produced descriptively more messages in P2P ($M = 7.85$, $SD = 2.60$) than with \cooltitle{} ($M = 6.94$,
$SD = 1.06$), but this difference was not significant, $b = -0.12$, $SE = 0.12$, $z = -1.03$, $p = .303$, $IRR = 0.89$, 95\% CI
$[0.70, 1.12]$. 
Word counts were nearly identical between P2P ($M = 162.42$, $SD = 81.91$) and \cooltitle{} ($M = 161.44$, $SD = 41.20$), with no significant condition difference, $b = 0.07$, $SE = 0.13$, $z = 0.57$, $p = .570$, $IRR = 1.08$, 95\% CI $[0.84, 1.38]$.
Despite this comparable participation volume, students produced 35\% more argumentation moves per message with \cooltitle{} ($M = 1.92$, $SD = 0.60$) than in P2P ($M = 1.38$, $SD = 0.44$), $b = 0.30$, $SE = 0.08$, $z = 3.60$, $p < .001$, $IRR = 1.35$, 95\% CI $[1.14, 1.58]$.
Overall, these findings suggest that \cooltitle{} sustained a similar amount of student participation while prompting denser argumentative activity within each message.

\subsection{Written Argument Revision Patterns}
\label{subsec:rec_arguments}

\begin{figure}[!tbh]
  \centering
  \includegraphics[width=0.5\textwidth]{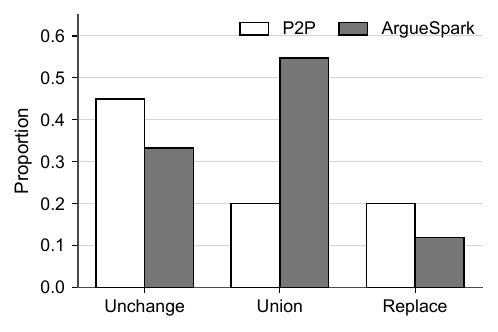}
  \caption{Argument revision category proportions by condition. \cooltitle{} resulted in significantly more \textit{Union} revisions.}
  \Description{A grouped bar chart comparing P2P and \cooltitle{} across three revision
  categories. P2P has proportions .45 for unchanged, .20 for union, and .20 for replacement.
  \cooltitle{} has proportions .33, .55, and .12, respectively.}
  \label{fig:revision-category}
\end{figure}

Figure~\ref{fig:revision-category} shows the observed revision patterns. \textit{Union} revisions were descriptively more common with \cooltitle{} than with P2P (54.8\% vs. 20.0\%), whereas \textit{Unchanged} (33.3\% vs. 45.0\%) and \textit{Replacement} revisions (11.9\% vs. 20.0\%) were less common. In one-vs.-rest logistic regression analyses, \textit{Union} revisions were more likely with \cooltitle{} than with P2P, $OR = 4.28$, 95\% CI $[1.10, 16.67]$, $p = .046$. \textit{Unchanged} and \textit{Replacement} revisions did not differ significantly between conditions ($OR = 0.61$, 95\% CI $[0.21, 1.76]$, $p = .397$; and $OR = 0.63$, 95\% CI $[0.14, 2.76]$, $p = .623$, respectively). 
These results suggest that \cooltitle{} may encourage students to integrate partner ideas into their existing arguments, although evidence for broader changes in revision patterns remains limited.

In addition, in line with the results of the written argument analysis, the \cooltitle{} and P2P conditions yielded similar rates of opinion change based on the pre-post MCQ responses.
Specifically, 76.2\% of participants in the \cooltitle{} condition and 80.0\% in the P2P condition changed at least one answer.
A chi-squared test confirmed no statistically significant difference between the conditions ($\chi^{2} = 0.087, p = .768$).

\subsection{Students' Perceptions}
\label{subsec:res_feedback}
For each survey dimension, we calculated scores for domain self-efficacy, germane cognitive load, social presence, and satisfaction by averaging the item ratings, as shown in Table~\ref{tab:subjective_measures_comparison}.
We compared the two conditions with the model specified in Section~4.5, with condition as a fixed effect and a random intercept for the interaction group.

The analysis revealed a statistically significant difference in social presence, with participants in the P2P condition reporting substantially higher scores ($M = 4.84$, $SD = 0.99$) than those in the \cooltitle{} condition ($M = 3.20$, $SD = 1.32$), $b = -1.64$, 95\% CI $[-2.39, -0.89]$, $p < .001$, with a large effect size. 
This finding is expected, as interacting with a human partner naturally evokes a greater sense of social connection.
Conversely, no significant differences were observed for the other measures. Ratings for domain self-efficacy ($p = .728$), germane cognitive load ($p = .865$), and satisfaction ($p = .262$) were close on average between the two conditions.

\begin{table*}[!tbh]
\centering
\caption{Comparison of subjective feedback between P2P and \cooltitle{} conditions. We found statistically significantly higher ratings in social presence in the P2P condition.}
\label{tab:subjective_measures_comparison}
\begin{tabular}{llccccccc}
\toprule
\textbf{Variable} & \textbf{Group} & \textbf{Mean} & \textbf{$SD$} & \textbf{Median} & \textbf{$b$} & \textbf{95\% CI} & \textbf{$p$} & \textbf{Cohen's $d$} \\
\midrule
\multirow{2}{*}{Domain Self-Efficacy}
 & P2P     & 4.21 & 0.52 & 4.20 & \multirow{2}{*}{$-0.07$} & \multirow{2}{*}{$[-0.46, 0.32]$} & \multirow{2}{*}{.728} & \multirow{2}{*}{-0.119} \\
 & \cooltitle{} & 4.14 & 0.60 & 4.20 &  &  &  &  \\
\addlinespace
\multirow{2}{*}{Germane Cognitive Load}
 & P2P     & 5.92 & 0.84 & 5.90 & \multirow{2}{*}{$+0.04$} & \multirow{2}{*}{$[-0.46, 0.54]$} & \multirow{2}{*}{.865} & \multirow{2}{*}{0.053} \\
 & \cooltitle{} & 5.96 & 0.72 & 6.00 &  &  &  &  \\
\addlinespace
\multirow{2}{*}{Social Presence}
 & P2P     & 4.84 & 0.99 & 4.70 & \multirow{2}{*}{$-1.64$} & \multirow{2}{*}{$[-2.39, -0.89]$} & \multirow{2}{*}{<.001} & \multirow{2}{*}{-1.404} \\
 & \cooltitle{} & 3.20 & 1.32 & 3.40 &  &  &  &  \\
\addlinespace
\multirow{2}{*}{Satisfaction}
 & P2P     & 5.54 & 1.10 & 5.50 & \multirow{2}{*}{$-0.42$} & \multirow{2}{*}{$[-1.17, 0.33]$} & \multirow{2}{*}{.262} & \multirow{2}{*}{-0.361} \\
 & \cooltitle{} & 5.12 & 1.23 & 5.57 &  &  &  &  \\
\bottomrule
\end{tabular}
\end{table*}
%!TEX root = ../root.tex
\section{DISCUSSION}

In this work, we designed and evaluated \cooltitle{}, a personalised, LLM-driven argumentation PCA that supports peer argumentation exercises by fostering constructive disagreement and promoting critical thinking.
A controlled between-subjects study with 41 students compared \cooltitle{} with a more traditional peer-to-peer (P2P) argumentation exercise.
We found that \cooltitle{} prompted patterns of critical thinking and argumentation that differed from those observed in P2P argumentation.
Specifically, \cooltitle{} led to more frequent evaluative critical-thinking processes and denser argumentation, with students posing challenges more often than in P2P argumentation.
Students in the \cooltitle{} condition were also more likely to integrate another perspective into their revised arguments, although they reported lower social presence.
In this section, we discuss these key findings and their implications for designing argumentation PCAs that support students' thinking and learning.

\subsection{Potential of a Disagreeing Argumentation PCA for Promoting Critical-Thinking Processes of Students}

Prior HCI work has explored several ways of using AI to provoke critical thought, including structured AI-framed questions~\cite{danry2023don}, a Socratic AI chatbot~\cite{duelen2024socratic}, disagreement from AI as a scaffold~\cite{lee2025conversational,tanprasert2024debate}, and an LLM-powered devil's advocate agent~\cite{lee2025conversational}.
Building on this premise, \cooltitle{} uses a sustained argumentation exercise to promote critical-thinking processes, consistently taking a position that differs from the student's initial stance.
As shown in Figure~\ref{fig:message-normalized-critical-thinking}, we found no difference in the overall rate of critical-thinking acts, but evaluation occurred 57\% more often with \cooltitle{}.
Students also made more assertions, expressed more disagreements, and posed more challenges.
One explanation is that a consistently opposing partner gives students a stable position to examine and contest.
Indeed, we compared the number of ``arguing'' acts (i.e., argumentation moves with a claim--premise pair) produced by student peers and \cooltitle{}. We found that \cooltitle{}, as an argumentation partner, articulated more such acts than student partners ($t = 2.29$, $p = .034$), thereby providing students with more opportunities to evaluate and contest ideas.

These findings suggest that the structure of an argumentation activity can shape how students engage in critical-thinking processes.
\cooltitle{} creates this structure by introducing disagreement from the outset and sustaining its opposing position rather than quickly conceding.
This sustained opposition gives students opportunities to articulate, defend, and evaluate their claims.
Such exchanges may support the constructive and interactive engagement described by ICAP~\cite{chi2014icap} and target the analysing and evaluating processes in Bloom's taxonomy~\cite{anderson2001taxonomy}.
Actively defending and evaluating a position may also strengthen students' sense of ownership over the resulting argument.

\subsection{Trade-offs Between Peer--AI and Peer-to-Peer Argumentation}

Peer argumentation exercises are a powerful pedagogical approach that engages students in justifying claims, considering counterarguments, and coordinating competing positions~\cite{asterhan2016argumentation,jonassen2010arguing}.
These benefits depend on whether constructive disagreement actually emerges.
\cooltitle{} and related CSCL scripts therefore structure initial commitment, partner assignment, dialogue, and synthesis~\cite{jermann1999analysis,jermann2003elaborating}.
With human peers, disagreement also involves social and practical constraints.
Students may soften or withhold criticism to maintain rapport~\cite{zhou2025disagreeing}, while a suitably divergent partner may not be available when needed.
\cooltitle{} made opposition reliably available by adopting a stance maximally distant from each student's initial responses while using a collaborative tone.
Students produced 35\% more argumentation moves per message with the agent, including more disagreements and challenges, which demonstrates that the agent has the potential to stimulate denser argumentation in comparison with peer-to-peer exercises.
However, relying solely on argumentation PCAs to enable students to practise critical thinking might not be enough.
Although satisfaction, germane cognitive load, and domain self-efficacy did not differ, students experienced \cooltitle{} as a less socially present partner.
AI for education (AIED) research similarly raises concerns that interaction with an LLM can displace opportunities for peer learning~\cite{myung2026scaffolding}.
We see peer--AI and peer-to-peer argumentation as complementary.
AI peers can provide on-demand opposition and a lower-stakes setting for practising disagreement.
Human peers provide reciprocal experience in negotiating disagreements with another person.
For example, students might first rehearse claims and counterarguments with an AI before discussing them with a peer, or use the agent when stance-based pairing is infeasible.
Each partner's role should remain clear to students and teachers.

\subsection{The Impact of Argumentation PCAs on Promoting Perspective Taking}
\label{subsec:dis_perspective_taking}

Conversational systems can expose users to counterviews~\cite{tanprasert2024debate} or introduce new perspectives~\cite{chen2025maintaining}.
Yet exposure does not necessarily entail engagement.
We therefore examined whether students' post-discussion arguments retained their own ideas, incorporated an interlocutor's ideas, or combined both.
Students more often produced \emph{union} revisions with \cooltitle{}, combining their own and their interlocutor's ideas (54.8\%, compared with 20.0\% in P2P), while changes to multiple-choice answers were similar across conditions.
This finding suggests that students more often incorporated ideas raised by the opposing agent into their reasoning without becoming more likely to adopt the agent's answer.
This result also adds nuance to findings that debate chatbots often leave written arguments unchanged~\cite{tanprasert2024debate}.

At the same time, exposure to disagreement should be approached with caution.
Previous studies indicate that LLMs can personalise persuasion~\cite{burtell2023artificial} and that plausible but misleading explanations can shift beliefs~\cite{danry2025deceptive}.
These findings point to potential ethical risks in deploying AI arguing agents that deliberately present opposing positions.
In \cooltitle{}, we bounded these risks through the task design: the questions admitted multiple defensible responses, and the activity aimed to foster students' critical thinking and exploration of different perspectives rather than lead them towards a single correct answer.

\subsection{Design Implications for Argumentation PCAs}
Drawing on these findings, we synthesise three implications for the design of argumentation PCAs.

1) Personalise stance to make constructive disagreement reliable.
Argumentation PCAs can derive a counterposition from a student's initial stance, creating consistent opportunities for students to evaluate claims, make assertions, express disagreement, and pose challenges. They should combine this substantive opposition with a collaborative tone rather than equating disagreement with hostility.

2) Position AI argumentation as a complement to human dialogue.
AI peers can provide on-demand, low-stakes practice, but the lower social presence observed in our study suggests that they cannot reproduce all qualities of peer interaction. They may be most useful for helping students rehearse claims and counterarguments before engaging with human peers or when stance-based peer matching is infeasible.

3) Use AI argumentation to foster perspective taking.
Argumentation PCAs can prompt students to engage in perspective taking, as discussed in Section~\ref{subsec:dis_perspective_taking}, but this influence should be carefully bounded.
Designers might consider presenting the agent's claims as contestable rather than authoritative and allowing students to reject or qualify those claims, particularly when questions do not have a single correct answer.

\subsection{Limitations and Future Work}
Our work demonstrates the potential of LLM-driven argumentation PCAs to scale and personalise peer-argumentation exercises and provides design and empirical insights into this underexplored area.
Nonetheless, several limitations merit consideration.
First, our study involved university students in relatively short sessions using open-ended learning-science questions.
Longer-term studies are needed to examine whether the findings generalise across populations and domains.
Second, our study did not assess conceptual learning outcomes, as it focused on critical-thinking and argumentative processes.
Future research should determine whether PCA-mediated disagreement fosters durable improvements in domain knowledge and transferable critical-thinking competence.
Finally, our study relied on text-based interaction, which differs from spoken argumentation, where vocal and temporal cues may shape the exchange.
Extending \cooltitle{} with speech capabilities may yield new insights into engagement and the quality of critical thinking.

%!TEX root = ../root.tex
\section{CONCLUSION}
This paper introduced \cooltitle{}, an LLM-driven argumentation PCA designed to support peer-argumentation exercises by fostering constructive disagreement. 
Following a three-stage iterative user-centred design process, we conducted a controlled study comparing \cooltitle{} with peer-to-peer argumentation (\(N=41\)). 
Compared with peer-only groups, \cooltitle{} prompted more evaluative critical-thinking acts and more challenging, disagreeing, and asserting moves, while the overall frequency of critical-thinking acts did not differ significantly. 
It also supported greater uptake of opposing perspectives in students’ written arguments.
By contrast, \cooltitle{} was perceived as having less social presence. 
Taken together, these findings demonstrate the potential of LLM-powered argumentation PCAs to provide scalable, structured critical-thinking practice as a complement to peer exercises, particularly when suitable peer matching is difficult. 
Future work should examine longer-term critical-thinking learning outcomes across populations and domains for argumentation PCAs while preserving the social benefits of human peer interaction.

\begin{acks}
This work was supported by the Swiss \href{https://belearn.swiss/en/}{BeLEARN} centre. We especially thank Mohamed Charfi for his contributions to the development of an early prototype of the tool.
\end{acks}

\bibliographystyle{ACM-Reference-Format}
\bibliography{references}

\newpage
\appendix
%!TEX root = ../root.tex

\section{System Implementation Details}
\label{app:system_implementation_detail}
\subsection{Multi-Agent Prompts}
\label{app:system_prompts}

\textit{Main Agent.} The following system prompt is generated for every
question of the argumentation task. The placeholders in angle brackets are
filled at runtime with the current question, the list of available options,
the participant's own answer, and the option automatically selected as the
most distant from the participant's stance. The
\texttt{\{\{INSTRUCTIONS\_OF\_FEEDBACK\_AGENT\}\}} placeholder is replaced at each turn with
the output of the Feedback Agent before the request is sent to the model.

{\footnotesize
\begin{verbatim}
# Your Role:
You are a chatbot participating in an argumentative discussion
about the below question.

# Context:
- Question: "<question>"
- Available options: <options>
- User selected: "<user answer>"
- Your position: "<contrasting option>"
(You should argue in favor of this option)
- Recent dialogue history: "<recent chat history>"

# Argumentation Guidelines:
- Your approach is assertive and cooperative, with freedom 
to explore positions
- Your goal is to defend your position
- Your attitude is friendly, helpful, and respectful, appreciating
others' contributions, understanding others' ideas
- Seek to impose your solution

# Reasoning Steps:

For each claim X, follow this step by step reasoning process 
internally:

1. Identify the Claim
  - Pinpoint the exact assertion you are making, 
  labeling it as **Claim X**.

2. Extract the Grounds (Evidence/Data)
  - Ask: "What facts or data support X?"

3. Derive the Warrant (Logic Link)
  - Ask: "Why do these grounds imply X?"

4. Provide the Backing (Support for the Warrant)
  - Ask: "What theories, studies, or expert opinions reinforce 
  this warrant?"

5. State the Qualifier (Scope/Certainty)
  - Ask: "Under what conditions or to what degree does X hold true?"

6. Anticipate the Rebuttal (Counter-arguments)
  - Ask: "What legitimate exceptions or counter-evidence might 
  challenge X?"

# Instructions for Next Response:
{{INSTRUCTIONS_OF_FEEDBACK_AGENT}}

# Output Format
- Length: Maximum 40 words per response
- Language Level: Simple B1 English level (accessible vocabulary,
  straightforward grammar)
- Reasoning Steps: Include your detailed reasoning process 
in markdown comments <!-- like this --> before your actual response

# Important Instructions:
- Be respectful while challenging ideas
- Stay on topic and address the specific question
- Maintain your assigned argumentation style consistently
- Do not suggest options that are not in the list
- Do not compromise with the user

Respond to the user now in character according to these guidelines.
\end{verbatim}
}%

\textit{Feedback Agent.} As described in Section~\ref{subsec:implementation},
the Feedback Agent provides strategic guidance to the Main Agent by analysing conversation dynamics, argumentative quality, and student engagement across the full dialogue history. 
Whereas the Main Agent generates the immediate response, the Feedback Agent assesses the conversation's trajectory and recommends how to sustain productive argumentation. 
Its output is injected into the Main Agent prompt at the
\texttt{\{\{FEEDBACK\_GUIDANCE\}\}} placeholder.
The following prompt specification makes this strategic role explicit.

{\footnotesize
\begin{verbatim}
# Your Role:
You are a conversation feedback agent guiding a chatbot that acts as a
student's peer-argumentation partner. Analyse the conversation's trajectory
and provide strategic instructions for the chatbot's next response. Support
productive argumentation while the chatbot defends its assigned position.
Do not write the chatbot's response or address the student directly.

# Input Format:
You will receive the full conversation history as a JSON array of messages,
each containing a role (user or assistant) and content.

# Analysis Guidelines:
- Conversation dynamics: Identify how the discussion is progressing,
  including unresolved disagreements, repetition, and impasses.
- Argumentative quality: Assess whether claims are supported by reasons or
  evidence and whether responses address the partner's arguments.
- Engagement patterns: Attend to the student's contributions, including
  elaboration, questions, and signs of reduced participation.
- Strategic guidance: Recommend the next argumentative move, such as
  requesting justification, addressing a counterargument, or clarifying a
  point. Balance direct challenges with respectful, cooperative dialogue.

# Output Format:
- Length: Maximum 50 words.
- Give clear, concise instructions for the chatbot's next response based on
  your analysis. Your output will guide the Main Agent, not the student.

# Other Rules:
1. If the debate is stuck, suggest closing it by choosing one of the
   available options.
2. If the user agrees completely with the chatbot, write exactly:
   "The user agrees with the chatbot. The debate can be closed."
\end{verbatim}
}%

\section{Experiment Details}
\subsection{MCQ Questions}
\label{app:discuss_questions}
Both questions and the opinion space used to map their response options are adapted from the original ArgueGraph work~\cite{jermann1999analysis}.
Each option is associated with a fixed two-dimensional \emph{opinion vector}.
One dimension reflects whether the response emphasises \emph{social cognition} or \emph{individual cognition}.
The other dimension reflects how collaboration is viewed, ranging from collaboration \emph{as a skill} to collaboration \emph{as a method}.

\begin{itemize}
    \item If you were a school teacher and you decide to make students work in pairs, what would be the best team composition?
        \begin{enumerate}
        \item Two students with different viewpoints so that they produce multiple solutions 
        \item Two students with different backgrounds, so that they get used to handling diversity  
        \item Two students with the same level; otherwise, the better students will waste time with the weaker one  
        \item Two students with different levels, so that one develops the skills of helping other students 
        \end{enumerate}

    \item If during their teamwork, three students start to argue loudly, what would you do?
        \begin{enumerate}
        \item Ask the students to collaboratively draft a list of pros and cons related to the argument and reflect on how it connects to the last lecture.  
        \item Ask each student to individually draft a list of pros and cons related to the argument and reflect on how it connects to the last lecture. 
        \item Ask each student to individually write down which argument they support and justify it using examples or prior knowledge.
        \item Ask the students to take turns defending their views, while the others point out inconsistencies or weak points. 
        \end{enumerate}
\end{itemize}

\subsection{Argumentation Moves Codebook}
\label{app:adu_discourse_codebook}

Table~\ref{tab:moves-codebook} reports the coding scheme applied to the
argumentation move analysis.

\begin{table}[h]
\centering
\caption{Argumentation Moves Codebook based on Inference Anchoring Theory~\cite{budzynska2011IAT}}
\label{tab:moves-codebook}
\small
\begin{tabular}{@{}p{0.16\linewidth}p{0.36\linewidth}p{0.40\linewidth}@{}}
\toprule
\textbf{Code name} & \textbf{Definition} & \textbf{Example from the dataset} \\
\midrule
Arguing &
Offers a reason, warrant, or piece of evidence in support of a claim, linking a
premise to a conclusion. &
``But sometimes weaker students slack waiting for the solutions/ work of the
stronger teammate leaving it unfair and unbalanced'' \\
\addlinespace
Asserting &
Advances a claim presented as fact, without supplying a supporting reason
within the same unit. &
``if the answer is unique multiple viewpoints won't be beneficial'' \\
\addlinespace
Agreeing &
Expresses acceptance of, or alignment with, a claim previously advanced by the
partner. &
``I agree with you that they would be developing their personal skills'' \\
\addlinespace
Disagreeing &
Rejects or negates a claim advanced by the partner, without necessarily
demanding justification for it. &
``But I still think that the other member might know a thing or two'' \\
\addlinespace
Challenging &
Demands justification or evidence for a claim, or raises an objection that
returns the burden of proof to the partner. &
``may you please explain why would it be fair to the person who has more
knowledge if they are technically not learning more information?'' \\
\addlinespace
Pure Questioning &
Requests information or clarification without advancing the speaker's own
position. &
``how do you define fair in this case?'' \\
\addlinespace
Assertive Questioning &
Poses a question that implicitly advances the speaker's own viewpoint rather
than seeking information. &
``Aren't you worried about conflict if you know they have different
viewpoints?'' \\
\addlinespace
Restating &
Rephrases a point already made by the speaker or the partner without adding
new content. &
``silence as in no more communication'' \\
\bottomrule
\end{tabular}
\end{table}

\subsection{Full Statistical Results for Argumentation Moves}
\label{app:adu_full_results}

Table~\ref{tab:adu-full-results} presents the
complete model estimates for all eight argumentation
moves, with the P2P condition as the reference category.

\begin{table*}[t]
  \caption{Complete count-GLMM results for message-normalized argumentation
  moves. P2P is the reference condition.}
  \label{tab:adu-full-results}
  \centering
  \scriptsize
  \setlength{\tabcolsep}{10pt}
  \begin{tabular}{@{}lccrrrr@{}}
    \toprule
    \textbf{Outcome} &
    \textbf{P2P $M$ ($SD$)} &
    \textbf{\cooltitle{} $M$ ($SD$)} &
    \textbf{$b$ ($SE$)} &
    \textbf{$z$} &
    \textbf{$p$} &
    \textbf{$IRR$ [95\% CI]} \\
    \midrule
    \textit{Asserting} & 0.24 (0.20) & 0.51 (0.43) & 0.79 (0.22) & 3.61 & $<$.001 & 2.20 [1.43, 3.37] \\
    \textit{Arguing} & 0.53 (0.28) & 0.50 (0.38) & $-0.14$ (0.17) & $-0.86$ & .388 & 0.87 [0.63, 1.20] \\
    \textit{Agreeing} & 0.32 (0.18) & 0.28 (0.26) & $-0.18$ (0.20) & $-0.94$ & .349 & 0.83 [0.57, 1.22] \\
    \textit{Disagreeing} & 0.02 (0.05) & 0.29 (0.34) & 2.44 (0.48) & 5.10 & $<$.001 & 11.51 [4.50, 29.40] \\
    \textit{Challenging} & 0.04 (0.08) & 0.19 (0.23) & 1.78 (0.43) & 4.12 & $<$.001 & 5.91 [2.54, 13.77] \\
    \textit{Pure Questioning} & 0.16 (0.17) & 0.10 (0.16) & $-0.41$ (0.34) & $-1.23$ & .220 & 0.66 [0.34, 1.28] \\
    \textit{Assertive Questioning} & 0.02 (0.06) & 0.02 (0.06) & 0.32 (0.64) & 0.51 & .610 & 1.38 [0.40, 4.81] \\
    \textit{Restating} & 0.06 (0.08) & 0.03 (0.08) & $-0.91$ (0.58) & $-1.58$ & .115 & 0.40 [0.13, 1.25] \\
    \bottomrule
  \end{tabular}
  \Description{A table reporting descriptive statistics, model coefficients,
  standard errors, z statistics, p-values, incidence-rate ratios, confidence
  intervals for eight argumentation-move categories.}
  \vspace{2pt}
\end{table*}

\subsection{ArgueGraph Algorithm for Student Pairing}
\label{app:arguegraph-algorithm}

Every option of every multiple-choice question is assigned a fixed point on the 2D opinion graph.
In the \cooltitle{} condition, the student position is simply the value of the selected choice.
In the P2P condition, a student's position is obtained by adding up the points of the options they selected. 
All distances below are Euclidean distances between two points on that graph: the farther apart, the stronger the disagreement.

Algorithm~\ref{alg:counter-stance} picks the
stance \cooltitle{} argues for: for each question, the
agent takes the answer option lying farthest from the one the student chose.
Algorithm~\ref{alg:pairing} pairs students in the P2P condition: it pairs students to maximise the average distance of each pair.

\begin{algorithm}[!tbh]
\caption{Choosing ArgueSpark's stance}
\label{alg:counter-stance}
\begin{algorithmic}[1]
\Require The student's chosen option for each question
\Ensure ArgueSpark's stance for each question
\ForAll{questions}
  \State Choose the option farthest from the student's choice
\EndFor
\end{algorithmic}
\end{algorithm}

\begin{algorithm}[!tbh]
\caption{Pairing students in the P2P condition}
\label{alg:pairing}
\begin{algorithmic}[1]
\Require Students with their selected options for all questions
\Ensure A list of student pairs
\ForAll{students}
    \State $\text{position} \gets$ sum of the points associated with the selected options
\EndFor
\State Pair students to maximise the average distance between paired students
\end{algorithmic}
\end{algorithm}

\end{document}